\documentclass[conference, a4paper]{IEEEtran}

\IEEEoverridecommandlockouts

\usepackage{booktabs}
\usepackage{graphicx}
\usepackage{multirow, makecell}

\usepackage{amsmath,amssymb,latexsym}
\usepackage{rotating}
\usepackage{lettrine}
\usepackage{textcomp}
\usepackage[table]{xcolor}
\usepackage{alltt}
\usepackage{hyperref}
\usepackage{xurl}
\usepackage{siunitx}
\usepackage{tabularx}
\usepackage{array}

\usepackage{xcolor}

\usepackage{flushend}

\usepackage[pscoord]{eso-pic}
\newcommand{\placetextbox}[3]{
  \setbox0=\hbox{#3}
  \AddToShipoutPictureFG*{
    \put(\LenToUnit{#1\paperwidth},\LenToUnit{#2\paperheight}){\vtop{{\null}\makebox[0pt][c]{#3}}}
  }
}

\title{A Discrete-Event Simulator for TSCH Networks
\thanks{This work was partially supported by the European Union under the Italian National Recovery and Resilience Plan (NRRP) of NextGenerationEU, partnership on ``Telecommunications of the Future'' (PE00000001 - program ``RESTART'').}
}

\author{
    \IEEEauthorblockN{
    Stefano Scanzio,
    Gianluca Cena
    }

    \IEEEauthorblockA{National Research Council of Italy (CNR--IEIIT), Italy.}

    Emails: stefano.scanzio@cnr.it, gianluca.cena@cnr.it
    \vspace{-0.2cm}
}

\begin{document}

\placetextbox{0.5}{1}{This is the author's version of an article that has been published in this journal.}
\placetextbox{0.5}{0.985}{Changes were made to this version by the publisher prior to publication.}
\placetextbox{0.5}{0.97}{The final version of record is available at \href{https://doi.org/10.1109/WFCS67029.2026.11511561}{https://doi.org/10.1109/WFCS67029.2026.11511561}}
\placetextbox{0.5}{0.05}{Copyright (c) 2026 IEEE. Personal use is permitted.}
\placetextbox{0.5}{0.035}{For any other purposes, permission must be obtained from the IEEE by emailing pubs-permissions@ieee.org.}
\maketitle
\thispagestyle{empty}
\pagestyle{empty}

\begin{abstract}
This work presents a realistic example of the use of TSCHmodeler, a discrete-event simulator for wireless sensor networks based on time slotted channel hopping. The simulator is written in Python, which makes it easy to use and adapt to different application contexts, including testing new techniques, evaluating scenarios before deploying real devices, or interfacing with the physical environment in a network‑digital‑twin fashion.

In the simple example we present, different network configurations are compared. Results are discussed with particular attention to how the simulator can be used to improve typical network performance indices such as latency and energy consumption.
\end{abstract}


\section{Introduction}
\label{sec:introduction}

Industrial wireless sensor networks (WSN) are rapidly evolving, driven by the need to ensure reliable communication and predictable latency in complex application scenarios.
Among the technologies available for connecting Internet of Things (IoT) devices, such as LoRaWAN \cite{11077648}, the time slotted channel hopping (TSCH) \cite{BALBI2025104164} protocol, which is part of the IEEE 802.15.4 standard \cite{10794632}, has distinguished itself for its ability to manage scheduled transmissions and the presence of mechanisms such as channel hopping, which mitigates interference and collisions.
In this context, preliminary evaluation of the achievable network performance is an essential step before the actual implementation and deployment of the real communication network.
To this end, both the scientific community and  industry make extensive use of simulation tools,
e.g., to estimate key indicators such as energy consumption and latency.
This paper presents a discrete event simulation environment called TSCHmodeler, designed to analyze such networks in a simple way.
TSCHmodeler is implemented in \texttt{Python}, which enables easy customization, quick implementation of new techniques about the protocol \cite{10540576,9903301}, and seamless integration into existing architectures, where it can act as a network digital twin. In addition, it can be used to check the effect of different configurations (e.g., schedules) on communication.

This work, after briefly presenting the simulator characteristics in the next Section~\ref{sec:simulator}, describes a usage example of the TSCHmodeler in Section~\ref{sec:experiment}, then in Section~\ref{sec:results} reports the obtained demonstrative results on the selected experiment, which precedes the concluding remarks reported in Section~\ref{sec:conclusions}.

\section{The Simulator}
\label{sec:simulator}
TSCHmodeler is a discrete-event simulator for TSCH networks fully implemented in \texttt{Python}, which makes use of the \texttt{SimPy} framework to manage simulation events.
Its current version is open source and can be downloaded from the repository in \cite{scanzio_2024_13869570}, together with all the configuration files for the experiments presented in this work.
Unlike more complex simulation tools and suites, it specifically focuses on the medium access control (MAC) layer.
Electromagnetic aspects of the physical layer (which are typically computationally expensive to evaluate, as they highly depend on the environment) and higher-layer protocols, such as the IPv6 Routing Protocol for Low-Power and Lossy Networks (RPL) for the automatic generation of the network topology,
were deliberately not implemented.
This choice practically leads to a drastic reduction in computational complexity and to a smoother learning curve for end users.

Relying on Python eases integration with third-party libraries, artificial intelligence frameworks (\texttt{TensorFlow} or \texttt{PyTorch}), and digital twin architectures that support adaptive parameter reconfiguration at runtime.
From the point of view of the accuracy of the simulated behavior, results demonstrate that, in spite of the above simplifications, excellent consistency is achieved with empirical data collected from implementations based on real hardware \cite{11202444}.

Regardless of these tangible benefits, the architecture of TSCHmodeler imposes some limitations related to the compromises we made in the design phase.
First, the decision not to model complex channel phenomena implies the use of a basic probabilistic approach, where each individual communication channel ($16$ channels, in the case of TSCH operating in the $\SI{2.4}{GHz}$ band)
was characterized by a specific frame delivery probability (FDR).
Second, the time granularity of discrete-event simulation is equal to one time slot: ignoring all timings within the time slot speeds up the simulation noticeably.
Third, TSCHmodeler currently supports only dedicated communication cells, whereas shared cells (used for asynchronous traffic and control messages) are not (yet) implemented. Nevertheless, industrial scenarios characterized by cyclic traffic typically rely on dedicated cells.

TSCHmodeler usage is very intuitive and relies on simple text files for configuration and a streamlined source code that can be easily modified.
Configuration files permit the user to define global parameters such as the duration of the simulation, the number of slots that make up a slot frame, the maximum number of retransmissions for each packet (retry limit), the type of data flows with the involved nodes, and their periodicity\footnote{See the files in the \texttt{conf} directory in \cite{scanzio_2024_13869570}.}.
A second configuration file defines the TSCH matrix.
Every cell is described in terms of slot and channel offsets, source and destination nodes (which are also used to specify the static topology of the network), and the FDR observed by frame exchanges on every single channel in both directions, i.e., for the data frame and the acknowledgment (ACK) frame\footnote{See the files in the \texttt{tsch} directory in \cite{scanzio_2024_13869570}.}.
ACK frames are sent in TSCH in the same slot as the related data frames, to notify the sender of correct reception.
The TSCH matrix permits to determine which pairs of network devices (source and destination) can communicate at any given time and what the related success probabilities are (in terms of the FDR). Its configuration defines the network topology and, consequently, the possible multi-hop communication paths.
These FDRs (which are parameters to provide to the simulator) depend on the specific pair of involved nodes and their positions, the channel they use for communication, and the kind (size) of exchanged frame.
Given these configuration files, TSCHmodeler produces complete logs of both the individual transmitted frames and the network devices, which enable post-analysis scripts to obtain various types of statistics, including those on energy consumption and transmission latencies.

\begin{figure}[t]
	\begin{center}
	\includegraphics[width=0.8\columnwidth]{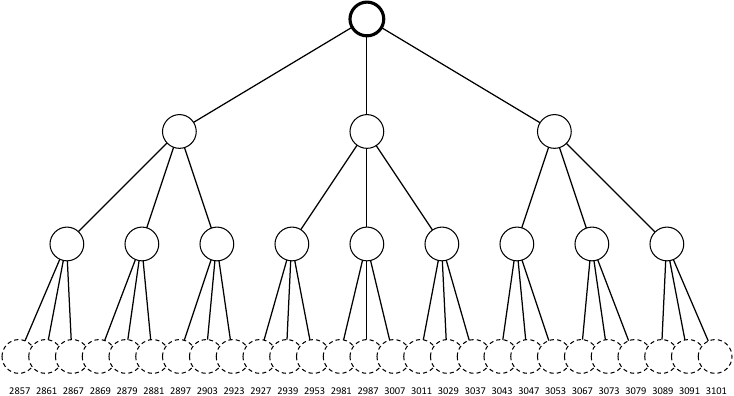}
	\end{center}
    \vspace{-5mm}
	\caption{Network under test (the numbers near the leaves indicate the generation periods of data flows, expressed in time slots).}
	\label{fig:arch}
    \vspace{-6mm}
\end{figure}

\subsubsection{State of the art}
Looking at the overall landscape of discrete-event simulation tools currently available for TSCH networks, it is possible to clearly position TSCHmodeler.
General-purpose simulators, such as ns-3 and OMNeT++, offer accurate modeling of all protocol layers, but have a very steep learning curve and require low-level programming skills to manage and modify the simulation environment, typically written in the C++ language.
On the opposite end, system emulators such as Cooja or OpenSim execute exactly the same binary code used by real devices. While ensuring faithful results, these platforms are computationally expensive and make experimentation of new protocol techniques rather complex, as they require the same effort that would be required to implement these changes on a real device.
There are also specialized simulators similar to TSCHmodeler, such as the 6TiSCH simulator or the TSCH-Sim framework written in JavaScript.
Both offer a different compromise between performance and usability, by implementing a much larger number of features, including, for example, the entire IPv6 architecture and dynamic routing mechanisms.
Its intrinsic simplicity, the use of the Python programming language, and the exclusive focus on the MAC layer, make TSCHmodeler an effective option for researchers and network managers/designers who want to analyze systems based on TSCH.
Additional details about the TSCHmodeler simulator are reported in \cite{11202444} and in the following \href{https://youtu.be/rCGy4W_6wE8}{\nolinkurl{https://youtu.be/rCGy4W_6wE8}}.

\section{Experiment}
\label{sec:experiment}

To illustrate the usage of TSCHmodeler, the sample network architecture reported in Fig.~\ref{fig:arch} was considered.
Each leaf node generates a periodic traffic with a period of about $\qty{60}{\second}$.
As reported in Fig.~\ref{fig:arch}, generation periods are slightly different from each other and are chosen as coprime numbers to prevent events related to distinct flows from taking place in a synchronous manner.
The architecture is a tree of depth three and a degree of three (each node has exactly three children).
The total number of nodes is $40$.

Four configurations were analyzed, characterized by different FDRs for data frames (we denote $\varsigma$ for short).
We assumed for simplicity that ACK frames are never lost.
Condition \textit{high} is characterized by $\varsigma=0.95$ (file \texttt{large\_40\_nodes\_0.95.conf}),
condition \textit{medium} by $\varsigma=0.85$ (\texttt{large\_40\_nodes\_0.85.conf}),
and condition \textit{low} by $\varsigma=0.75$ (\texttt{large\_40\_nodes\_0.75.conf}).
Condition \textit{ch} is characterized by an FDR that, on average, is equal to $\overline\varsigma=0.85$ (file \texttt{large\_40\_nodes\_0.85\_ch.conf}), but each channel has a distinct delivery ratio.
Starting from channel 1 to channel 16, the values of $\varsigma$ are $0.75$, $0.763$, $0.777$, $0.79$, $0.803$, $0.817$, $0.83$, $0.843$, $0.857$, $0.87$, $0.883$, $0.897$, $0.91$, $0.923$, $0.937$, $0.95$, respectively.

The above files can be found in the \texttt{conf} directory in \cite{scanzio_2024_13869570}.
Concerning power consumption, we relied on the nominal values of OpenMote B devices with the TI CC2538 System-On-Chip $\mathrm{\mu}$C and the Atmel AT86RF215 radio chip \cite{10158374} to send and receive a \qty{127}{\byte} packet.
Regarding the other configuration parameters, we used typical values of TSCH networks.
The duration of each experiment was set to \qty{1}{year}.

\section{Results}
\label{sec:results}

\begin{table*}[h]
\centering
\caption{TSCHmodeler simulation results.}
\vspace{-0.2cm}
\label{tab:results}
\begin{tabular}{|l|cccccc|cccc|}
\hline
\textbf{Condition} & $d_{\mathrm{min}}$ & $\mu_d$ & $\sigma_d$ & $d_{\mathrm{p99}}$ & $d_{\mathrm{p99.9}}$ & $d_{\mathrm{max}}$ & $P$ & $P_{\mathrm{send}}$ & $P_{\mathrm{rec}}$ & $P_{\mathrm{listen}}$ \\
& \multicolumn{6}{c|}{(ms)} & \multicolumn{4}{c|}{($\mu W$)} \\
\hline
\textit{high }($\varsigma = 0.95$)          & 300 & 3516.8 & 1554.8 & 8300 & 10840 & 19340 & 3246.68 & 399.05 & 380.86 & 2466.77\\ \hline
\textit{medium} ($\varsigma = 0.85$)          & 300 & 4469.7 & 2265.3 & 11580 & 15300 & 30280 & 3298.20 & 429.02 & 425.65 & 2443.53\\ \hline
\textit{low} ($\varsigma = 0.75$)          & 300 & 5735.6 & 3109.9 & 15500 & 20580 & 40940 & 3363.52 & 467.01 & 482.43 & 2414.08 \\ \hline
\textit{ch} ($\overline\varsigma = 0.85$ with channel hopping) & 300 & 4464.3 & 2253.2 & 11500 & 15140 & 28800 & 3298.00 & 428.90 & 425.48 & 2443.62 \\ \hline
\end{tabular}
\vspace{-5mm}
\end{table*}

The above experimental conditions were selected to show how the simulator can be used to easily determine the impact of channel quality and the channel hopping mechanism on the most relevant performance indicators related to industrial sensor networks, namely, latency and power consumption.
Results
are reported in Table~\ref{tab:results},
which includes statistics related to latency, i.e., minimum ($d_{\mathrm{min}}$), average ($\mu_d$), standard deviation ($\sigma_d$),
99-percentile ($d_{\mathrm{p99}}$),
99.9-percentile ($d_{\mathrm{p99.9}}$),
and maximum ($d_{\mathrm{max}}$),
as well as statistics related to power consumption, i.e.,
total consumption ($P$),
for sending the data frames and receiving the corresponding ACK ($P_{\mathrm{send}}$),
for receiving the data frames and sending the corresponding ACK ($P_{\mathrm{rec}}$),
and wasted for idle listening ($P_{\mathrm{listen}}$).
The idle listening phenomenon occurs when, in a certain slot, a node keeps its radio on to monitor the wireless channel for potential incoming traffic,
but no frame is actually transmitted there.

By using TSCHmodeler, a system designer who needs to size the network can quickly analyze the effects of different channel error conditions on performance indicators.
When the FDR decreases from $\varsigma=0.95$ (\textit{high} condition) to $\varsigma=0.75$ (\textit{low} condition), the mean latency $\mu_d$ is only partially affected, while other indicators, more important for real-time industrial applications, such as high-order percentiles
and the maximum $d_{\mathrm{max}}$ on latency almost double.
For instance, $d_{\mathrm{p99.9}}$ increases from about \qty{10}{\second} to about \qty{20}{\second}.
When channel conditions worsen, an increase in power consumption is also observed, which is due to the larger number of packets that must be sent and received (because of retransmissions) and depends on the contributions $P_{\mathrm{send}}$ and $P_{\mathrm{rec}}$.
The total power consumption grows from \qty{3246.68}{\mu\watt} of the \textit{high} condition up to \qty{3363.52}{\mu\watt} of the \textit{low} condition.

After this preliminary analysis, if latencies on some links are deemed not acceptable for the specific application context, the network designer can, e.g., make them shorter and more deterministic by allocating these links more cells in the TSCH matrix.
Then, the simulator is run again to evaluate the new performance indicators.
The operation is manually repeated until an adequate configuration is obtained.
\begin{figure}[t]
	\begin{center}
	\includegraphics[width=\columnwidth]{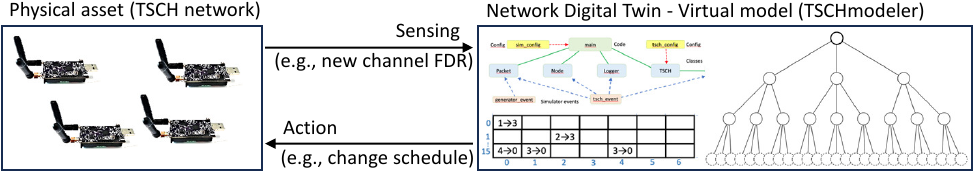}
	\end{center}
    \vspace{-5mm}
	\caption{Schema of a possible network digital twin architecture.}
	\label{fig:ndt}
    \vspace{-5mm}
\end{figure}
Conversely, this process can be performed automatically in the case of network digital twins (Fig.~\ref{fig:ndt}), by linking the virtual model of the network implemented by the simulator with the physical asset (network) and checking measurements performed on the physical asset against simulated results.
This approach permits to dynamically determine at run time an optimal parameter set for the network, which will be used
to generate suitable actions aimed at improving the behavior of the physical asset.

The \textit{ch} condition, instead, has been used to analyze the effectiveness of the channel hopping mechanism.
As expected, even if some channels exhibit unsatisfactory behavior (low FDR, e.g., channel 1), the average network performance closely resembles the case in which all channels behave uniformly, that is, when their FDRs are close to the mean FDR for the entire link (i.e., $\overline\varsigma=0.85$) \cite{10158374}.
In this case, the simulator could be used to study the impact of black/white listing techniques or
be included in the control loop of a digital twin to automatically prevent transmissions on bad channels.
Black-listing techniques remove from the channel hopping list those channels with the worst FDR, while white-listing techniques select only the best channels.
The simulation time for a 1-year simulation on an $\text{Intel}^\text{\textregistered} \text{Xeon}^\text{\textregistered} \text{w7-3455}$ CPU running at \qty{4.8}{\GHz} is \qty{32}{\minute}.

\section{Conclusions}
\label{sec:conclusions}
In this work, the TSCHmodeler simulator has been presented by means of a few significant examples.
Among its distinguishing characteristics, TSCHmodeler is easy to learn, modify, and integrate with other tools.
This makes it a valuable choice in many application contexts related to industry.
Future work includes releasing the new version of TSCHmodeler, which improves some features, such as channel modeling.
\bibliographystyle{IEEEtran}
\bibliography{bibliography}

\end{document}